\documentclass[sigconf]{acmart}

\usepackage{booktabs}
\usepackage{graphicx}
\usepackage{balance}

\newcommand{\R}{\mathbb{R}}
\newcommand{\E}{\mathbb{E}}
\newcommand{\N}{\mathcal{N}}
\newcommand{\iid}{i.i.d.}
\newcommand{\pool}{{\mathrm{pool}}}

\newcommand{\BV}{\mathrm{BV}}
\newcommand{\BVnc}{\mathrm{BV}_{\mathrm{nc}}}
\newcommand{\CRC}{\mathrm{CRC}}
\newcommand{\CRCnc}{\mathrm{CRC}_{\mathrm{nc}}}
\newcommand{\SNR}{\mathrm{SNR}}
\newcommand{\Tc}{T_c}
\newcommand{\hetscale}{\eta}

\copyrightyear{2027}
\acmYear{2027}
\setcopyright{cc}
\setcctype{by}
\acmConference[KDD '27]{Proceedings of the 33rd ACM SIGKDD Conference on Knowledge Discovery and Data Mining V.1}{August 01--05, 2027}{San Jose, CA, USA}
\acmBooktitle{Proceedings of the 33rd ACM SIGKDD Conference on Knowledge Discovery and Data Mining V.1 (KDD '27), August 01--05, 2027, San Jose, CA, USA}
\acmDOI{10.1145/3862868.3871578}
\acmISBN{979-8-4007-3134-1/2027/08}
\begin{document}

\title[Noise-Corrected Diagnostics for Panel Time Series]{When Do
  Hierarchical Models Work in Panel Time Series? \\A Noise-Corrected
  Diagnostic and Validation Benchmark}

\author{Valentina V. Kuskova}
\orcid{0000-0003-4716-2544}
\affiliation{%
  \institution{Lucy Family Institute for Data \& Society  \\University of Notre Dame}
  \city{Notre Dame}
  \state{Indiana}
  \country{USA}}
\email{vkuskova@nd.edu}

\author{Dmitry Zaytsev}
\orcid{0000-0002-0902-3896}
\affiliation{%
  \institution{Lucy Family Institute for Data \& Society  \\ University of Notre Dame}
  \city{Notre Dame}
  \state{Indiana}
  \country{USA}}
\email{zaytsevdi2@gmail.com}

\author{Michael Coppedge}
\orcid{0000-0002-4865-6901}
\affiliation{%
  \institution{Department of Political Science  \\University of Notre Dame}
  \city{Notre Dame}
  \state{Indiana}
  \country{USA}}
\email{mcoppedg@nd.edu}

\renewcommand{\shortauthors}{Valentina V. Kuskova, Dmitry Zaytsev, and Michael Coppedge}

\begin{abstract}
Choosing between pooled and hierarchical estimators in panel time
series is commonly guided by measured cross-unit heterogeneity. We
show that conventional heterogeneity indices systematically confound
true coefficient variation with estimation noise that increases as
per-unit series length decreases, causing thresholds calibrated on one
panel geometry to fail on another. We introduce a noise-corrected
heterogeneity diagnostic, a null-debiased cross-sectional dependence
statistic, and a reproducible benchmark for evaluating panel
estimator-selection diagnostics. The benchmark comprises two tasks:
recovering a panel's latent generating regime and predicting, from
pre-fit statistics alone, whether hierarchical modeling improves over
its pooled component. Across held-out synthetic conditions, the
corrected diagnostic identifies generating regimes with 95.6\%
accuracy, against 77.2\% for the conventional index, 91.9\% and
90.8\% for DerSimonian--Laird and REML, and 99.2\% for a recalibrated
Pesaran--Yamagata slope-homogeneity statistic, which detects
heterogeneity but, unlike the corrected index, does not measure it.
On the estimator-outcome task, a signal-to-noise statistic
predicts when hierarchical modeling is beneficial with an AUC of
0.90 for two estimator families, ahead of a cross-validation-based
linear selector (AUC 0.83). Applied to a
134-country democracy panel, the corrected diagnostic shows that
heterogeneity does not distinguish the region where hierarchical
estimation fails to help: the region has the shortest series, and
its apparent excess heterogeneity under the conventional index is
estimation noise. On a second real panel of daily equity-index
volatility, the diagnostic's opposite reading (homogeneous dynamics,
common factor) is confirmed by held-out forecasting: demeaning is
the decision that matters, and hierarchy adds nothing to pooled
estimation. We release the complete benchmark, synthetic generators,
evaluation protocol, and reproducible artifacts.
\end{abstract}


\maketitle

\section{Introduction}
\label{sec:intro}

Panel time series, or many units, each observed over a limited
window, force a modeling decision before any model is fit: pool
the units and estimate one shared dynamic, fit a hierarchical
model that borrows strength while allowing per-unit deviations
through empirical-Bayes shrinkage~\cite{efron1973,morris1983,
epskamp2018mlvar}, or demean to absorb common
shocks~\cite{pesaran2004}. The decision recurs across
econometrics, where specification tests have long guided the
choice among pooled, fixed-effects, and random-effects
models~\cite{hausman1978,swamy1970,pesaran2008}, and across
the time-series machine-learning methods that now fit neural
dynamics to panels of countries, patients, or
markets~\cite{bussmann2021,tank2018}. The standard guidance keys
the choice to measured heterogeneity: if coefficients vary enough
across units, hierarchy should pay.

This paper's starting point is that the measurement itself is
broken. The natural heterogeneity index, which is the cross-unit
dispersion of per-unit regression coefficients, confounds two
quantities: true coefficient dispersion, which is a property of
the system, and estimation noise, which is a property of the
sample and grows as per-unit series length $\Tc$ shrinks. Under a
fixed data-generating process with fixed true dispersion, the raw
index doubles as $\Tc$ falls from 80 to 15
(Figure~\ref{fig:truth}). The consequences follow immediately:
any threshold calibrated at one series length is uninterpretable
at another; short-series units and regions look spuriously
heterogeneous; and, as we demonstrate on a real democracy panel,
readings of \emph{which units are heterogeneous} can be artifacts
of \emph{which units are short}.

We correct the index. Writing the cross-unit variance of
estimated coefficients as true dispersion plus mean squared
standard error, we subtract a plug-in estimate of the latter,
entry by entry. The correction is Swamy's dispersion estimator
for random-coefficient panels~\cite{swamy1970}, the same moment
difference that underlies DerSimonian--Laird estimation of
between-study variance in meta-analysis~\cite{dersimonian1986},
applied per entry of a panel VAR and truncated at zero. The
corrected diagnostic $\BVnc$ estimates true dispersion, and its
thresholds transfer far better across panel geometries because
the statistic's first-order dependence on them is removed. A
parallel correction debiases the cross-sectional dependence index
$\CRCnc$.

The paper's deliverable is a benchmark and its reference entry: a
four-regime generator family with explicit heterogeneity,
dependence, and nonlinearity parameters, a calibration/held-out
protocol with disjoint seed streams, and per-condition scoring on
two tasks, recovery of the latent generating regime and prediction
of realized estimator outcomes from pre-fit statistics alone. To
our knowledge it is the first standardized protocol for evaluating
pre-fit panel diagnostics. Two real panels anchor it in real
decision problems, and a frozen length--heterogeneity sweep with a
draw-exact regeneration verifier ties diagnostic readings to
realized estimator outcomes.

Our contributions are as follows.
\begin{itemize}
\item \textbf{A noise-corrected pre-fit diagnostic.} A
calibrated effect-size diagnostic in the Swamy lineage for
cross-unit coefficient dispersion, a null-debiased
residual-correlation index, and a canonical recipe robust to the
degeneracies of real panels: within-unit constant variables,
near-singular designs, and unbalanced series lengths
(Section~\ref{sec:diag}).
\item \sloppy \textbf{Held-out validation with transferable
thresholds.} Thresholds derived on a calibration set recover the
generating regime at 95.6\% accuracy (stratified bootstrap 95\%
CI 94.6--96.4) on held-out shifts of series length,
cross-section size, dimension, and functional form, versus 77.2\%
for the raw recipe, which falls to 25\% under $\Tc$-shift. The
same protocol scores precision-weighted DerSimonian--Laird and
REML (91.9\%, 90.8\%) and, leading the task, the
Pesaran--Yamagata statistic recalibrated by our rule (99.2\%),
which detects heterogeneity without measuring it. On the
estimator-outcome task, a pre-fit signal-to-noise statistic
separates panels where the hierarchy pays with AUC 0.90 for a
neural and a linear estimator family, ahead of a
cross-validation-based selector (AUC 0.83; paired difference
excludes zero) (Sections~\ref{sec:synth}, \ref{sec:suffstat}).
\item \textbf{Two real panels with opposite readings, both
borne out.} On the V-Dem democracy panel, the raw index reads the
region where hierarchical estimation fails to help as among the
most heterogeneous; the corrected index, with bootstrap intervals,
shows that heterogeneity does not distinguish that region, whose
distinguishing property is the shortest series. On a panel of
daily equity-index volatility the diagnostic reads the opposite
cell, and held-out forecasting with the same frozen estimators
confirms it: demeaning improves every estimator family and
hierarchy adds nothing to pooled estimation
(Section~\ref{sec:vdem}).
\item \textbf{A mechanism study of the failure regime.}
Paired, controlled experiments fail to reproduce the failure
under either natural mechanism, short series per se or
shared-prior conflict in mixed-length panels, at detectable effect
sizes, while an ordinal signal-to-noise statistic rank-orders
regions as empirical hierarchy benefit does; the same noise
inflation appears inside the estimator's learned scale $\tau^2$
(Section~\ref{sec:failure}).
\item \textbf{An open benchmark, tooling, and practitioner
guidance.} The diagnostic library, the generator suite and its
evaluation protocol (against which any panel heterogeneity
diagnostic can be scored), the frozen sweep with regeneration
verifier, all per-replication artifacts, and a set of concrete
rules for the cases the diagnostic flags as borderline
(Section~\ref{sec:benchmark}).
\end{itemize}

Throughout, the hierarchical neural estimator (H-NAVAR, a
hierarchical extension of NAVAR~\cite{bussmann2021}) is an
\emph{instrument}, not a contribution: the object of the paper is
the diagnostic and what it reveals.

\section{Related Work}
\label{sec:related}

\paragraph{Neural causal discovery for time series.}
Neural Granger-style methods replace linear lag models with
flexible function approximators while preserving the
temporal-precedence identification
argument~\cite{glymour2019review,vowels2022survey,tank2018,khanna2019}.
Component-architectured methods such as NAVAR~\cite{bussmann2021},
where each predicted component is a separate network and edge
scores are derived from contribution magnitudes, are the closest
baseline, and H-NAVAR builds on that architecture without an
acyclicity constraint, since temporal precedence resolves cycles
at the lag-resolved level. Generator-based methods such as
interpretable GVAR~\cite{marcinkevics2021gvar} model a single
multivariate series and do not address the pooling-versus-hierarchy
decision across \emph{units}.

\paragraph{Hierarchical and multilevel time series models.}
Multilevel VARs~\cite{epskamp2018mlvar,bringmann2013} build on
classical empirical-Bayes shrinkage~\cite{efron1973,morris1983};
mlVAR~\cite{epskamp2018mlvar} is the natural linear analogue of
H-NAVAR, and Bayesian hierarchical VARs~\cite{koop2010,koop2013}
provide full posterior uncertainty at higher cost.

\paragraph{Diagnostics and heterogeneity measurement.}
Pre-fit panel diagnostics have long guided the choice among
fixed-effects, random-effects, and pooled specifications in
econometrics~\cite{hausman1978,pesaran2004}. The lineage of our
correction is explicit. Swamy~\cite{swamy1970} introduced the
random-coefficient model and its dispersion estimator, the
cross-unit covariance of per-unit least-squares estimates minus
their average estimated sampling covariance; the same moment
difference reappears as the DerSimonian--Laird estimator of
between-study variance in meta-analysis~\cite{dersimonian1986}.
Slope-homogeneity \emph{testing} builds on the same quantity:
Pesaran and Yamagata~\cite{pesaran2008} standardize Swamy's
dispersion statistic under the null so that it is valid when the
cross-section is large relative to the series length, and their
test is the standard tool for the short-$\Tc$ setting of this
paper. Our $\CRC$ index is related to Pesaran's CD statistic for
cross-sectional dependence~\cite{pesaran2004}. The differences from this literature are in use, not in the
estimator. Classical diagnostics are significance tests; ours are
calibrated effect-size estimates whose thresholds are meant to
transfer across panels, and which yield the quantities (a
dispersion estimate, a noise floor, their ratio) on which the
outcome prediction of Section~\ref{sec:suffstat} rests. We are not
aware of Swamy's estimator having been used as a calibrated
pre-fit selection diagnostic, or of a held-out protocol for
scoring such diagnostics; Section~\ref{sec:heldout} enters the
Pesaran--Yamagata statistic into that protocol alongside ours.

\paragraph{V-Dem dataset and democracy dynamics.}
The Varieties of Democracy
project~\cite{coppedge2017,coppedge2020vdem} produced one of the
most fine-grained panels of political-institutional indicators;
prior analyses estimate causal sequences in
democratization~\cite{coppedge2017,boix2003} with qualitative
comparative analysis or linear panel models. We treat V-Dem as a
test case for the diagnostic, not as a substantive contribution.

\section{Setting and Estimator Families}
\label{sec:setting}

\subsection{Panel and Notation}

Let $\{y_{c,t}\}_{c=1,t=1}^{C,\Tc}$ be a panel of $N$-dimensional
time series, where $C$ is the number of units, $\Tc$ the
(possibly variable) length of unit $c$'s series, and $K$ the lag
order. For unit $c$ at time $t$, the lag tensor is
$\mathbf{X}_{c,t} \in \R^{N \times K}$ and the target is
$y_{c,t} \in \R^N$. All variables are standardized to zero mean
and unit variance across the stacked panel.

\subsection{The NAVAR Family}

A NAVAR model~\cite{bussmann2021} estimates target $j$ as a sum
of source-specific contributions plus a bias,
\begin{equation}
  \hat{y}^{(j)}_{c,t} = \beta_j + \sum_{i=1}^{N}
  f_{ij}\bigl(\mathbf{X}^{(i)}_{c,t}\bigr),
  \label{eq:navar}
\end{equation}
where each $f_{ij}: \R^K \to \R$ is a one-hidden-layer network
with hidden width $H$ and softplus activations, and
$\mathbf{X}^{(i)}_{c,t} \in \R^K$ holds the $K$ lagged values of
source $i$. The causal score for edge $i \to j$ is
$S_{ij} = \mathrm{std}_t\bigl(f_{ij}(\mathbf{X}^{(i)}_{c,t})\bigr)$.

\emph{H-NAVAR} decomposes each unit's prediction into a shared
pool and a unit-specific deviation,
\begin{equation}
  \hat{y}_{c,t}
   = f_\pool(\mathbf{X}_{c,t}) + \delta_c(\mathbf{X}_{c,t}),
   \qquad c = 1, \ldots, C,
   \label{eq:hnavar}
\end{equation}
where $f_\pool$ and $\{\delta_c\}$ are NAVAR-structured networks
of identical architecture. A hierarchical prior penalises each
delta's expected squared contribution relative to a learnable
per-edge scale $\tau^2$; the loss adds $\ell_1$ sparsity on pool
and delta contributions and a weak prior on $\log\tau^2$ that
breaks the scale ridge between $\tau^2$ and delta magnitude. All
parameters are trained jointly after a warmup without the penalty;
checkpoint selection uses per-unit held-out MSE on the
chronologically last 10\% of each unit's windows, so no estimator
sees the future (Appendix~\ref{app:hyperparams},
Table~\ref{tab:hyper}).

\subsection{Estimator Families and the Internal Baseline}
\label{sec:poolab}

Four estimator families recur throughout. \textbf{Pool~A} is a
standalone pooled NAVAR trained purely for predictive accuracy on
the stacked panel. \textbf{Pool~B} is the pool component of a
jointly trained H-NAVAR with all deltas zeroed at evaluation:
identical architecture to Pool~A but shaped by the hierarchical
objective. \textbf{H-NAVAR} is the full model.
\textbf{Cold-start} fits one NAVAR per unit with no pooling. The
linear hierarchical baseline mlVAR appears in
Appendix~\ref{app:tables}. The four families separate two
decisions that must not be conflated. The \emph{decomposition}
decision asks whether unit-specific deltas add value over the
hierarchical model's own pool; it is answered by H-NAVAR versus
Pool~B, which isolates the marginal contribution of the deltas
(comparing against Pool~A would conflate it with the change in
pool training regime), and it is the decision the diagnostics of
this paper inform. The \emph{prediction-selection} decision asks
which independently optimized estimator has the lowest held-out
error; it is answered on absolute MSE, and the two decisions can
have different answers on the same panel
(Section~\ref{sec:vdemoutcome}). Every claim about the diagnostic
is scoped to the decomposition decision unless stated otherwise.

\section{A Noise-Corrected Pre-Fit Diagnostic}
\label{sec:diag}

\subsection{Raw Indices and Their Length-Dependence}
\label{sec:rawdiag}

Two pre-fit indices summarize a panel. The
\emph{beta-variance} index measures cross-unit coefficient
dispersion: fit a linear lag model per unit by least squares and
average, over coefficient entries, the cross-unit standard
deviation of the estimates,
\begin{equation}
  \BV = \frac{1}{|\mathcal{J}|}\sum_{(i,j)\in\mathcal{J}}
  \sqrt{\widehat{\mathrm{Var}}_c\bigl(\hat\beta_{c,ij}\bigr)}.
  \label{eq:bvraw}
\end{equation}
The \emph{cross-residual-correlation} index $\CRC$ is the mean
absolute correlation of per-unit residuals over unit pairs and
variables. High $\BV$ argues for hierarchy over pooling; high
$\CRC$ argues for demeaning; jointly they place a panel in a
$2{\times}2$ of generating regimes, each with a recommended
estimator family. Both indices are biased upward at short $\Tc$,
and the bias is first-order. For any entry,
\begin{equation}
  \mathrm{Var}_c\bigl(\hat\beta_{c,ij}\bigr)
  = \tau^2_{ij}
  + \E_c\bigl[\mathrm{se}^2_{c,ij}\bigr],
  \label{eq:decomp}
\end{equation}
where $\tau^2_{ij}$ is the true cross-unit dispersion of the
coefficient and $\mathrm{se}^2_{c,ij}$ the sampling variance of
unit $c$'s estimate, which scales as $1/T_{\mathrm{eff}}$.
The raw index measures signal plus noise; when series are short
the noise term dominates, and a threshold calibrated at one $\Tc$
has no meaning at another. For $\CRC$, the null expectation of an
absolute correlation over $T$ observations is $\E_0|r| =
\sqrt{2/(\pi(T-2))}$ to first order, so short series inflate
apparent dependence in the same way.

\subsection{The Corrected Indices}
\label{sec:corrected}

The decomposition~\eqref{eq:decomp} implies the correction. For
each entry, subtract a plug-in estimate of the mean sampling
variance and truncate at zero:
\begin{align}
  \hat\tau^2_{ij} &= \max\Bigl(0,\;
    \widehat{\mathrm{Var}}_c\bigl(\hat\beta_{c,ij}\bigr)
    - \frac{1}{C}\sum_c \widehat{\mathrm{se}}^2_{c,ij}\Bigr),
  \label{eq:dl}\\
  \BVnc &= \frac{1}{|\mathcal{J}|}\sum_{(i,j)\in\mathcal{J}}
    \sqrt{\hat\tau^2_{ij}},
  \label{eq:bvnc}
\end{align}
with $\widehat{\mathrm{se}}^2_{c,ij} = \hat\sigma^2_{c,i}
[(\mathbf{X}_c^\top \mathbf{X}_c)^{-1}]_{jj}$ from the per-unit
regression. This is Swamy's dispersion
estimator~\cite{swamy1970}, entry by entry and truncated at zero,
and equivalently the DerSimonian--Laird moment
difference~\cite{dersimonian1986} with unit weights. Four
assumptions underlie the decomposition and its plug-in: per-unit
estimates are conditionally unbiased for their unit's
coefficients; coefficient heterogeneity is uncorrelated with
estimation error; the sampling variances $\widehat{\mathrm{se}}^2$
are correctly specified (the implementation uses the conventional
least-squares expression; a heteroskedasticity- and
autocorrelation-consistent plug-in is evaluated as a sensitivity
check in Section~\ref{sec:vdemdiag}); and coefficient targets are
comparable across units.
Analogously,
\begin{equation}
  \CRCnc = \mathrm{mean}_{\,\mathrm{pairs},\,\mathrm{vars}}
  \max\bigl(0,\; |r| - \E_0|r|\bigr).
  \label{eq:crcnc}
\end{equation}
The null value $\E_0|r|$ is a large-sample approximation for
correlations between independent series and does not account for
the degrees of freedom absorbed by per-unit fitting; a fitted
null (permutation or parametric, mirroring the full residual
pipeline) is the more exact alternative
(Section~\ref{sec:limits}).
Alongside $\BVnc$ we report the \emph{noise floor},
$\mathrm{mean}_{ij}\sqrt{\tfrac{1}{C}\sum_c
\widehat{\mathrm{se}}^2_{c,ij}}$, so that observed dispersion is
always presented as signal and noise separately, and the
signal-to-noise ratio $\SNR = \BVnc / \mathrm{floor}$, which
returns in Section~\ref{sec:failure}.

The truncation in~\eqref{eq:dl} induces a small positive bias
near the null that shrinks with $\Tc$; it is visible in the null
cells of Figure~\ref{fig:truth} and produces the detection floor
quantified in Section~\ref{sec:heldout}. We report it rather than
tune it away.

\subsection{Canonical Recipe and Real-Data Degeneracies}
\label{sec:recipe}

Indices computed under different recipes are not comparable, so
the correction requires one fixed computation: global
$z$-normalisation of the stacked panel; per-unit least squares at
diagnostic lag order $K_{\mathrm{diag}} = 1$ regardless of the
downstream model, with a per-unit intercept; and a
degrees-of-freedom floor (residual dof $\geq 5$) below which a
unit is excluded. Real panels break textbook least squares: in
the democracy panel, 116 of 134 countries have at least one
variable constant within their window (binary event indicators
are constant for 73--80 countries), making the per-unit design
singular, and near-constant variables make it numerically
indefinite. The recipe therefore drops, per unit, lag columns
without within-unit variation; inverts through a Hermitian
pseudo-inverse, which guarantees nonnegative sampling variances;
masks entries whose $\widehat{\mathrm{se}}^2$ exceeds an
information floor (4.0 on the normalised scale), since they carry
no slope information and destabilize the moment difference; and
aggregates the correction \emph{per entry} over the units in
which that entry is estimable, requiring at least five. When units
differ in length and share a calendar end, the residual pairs
entering $\CRCnc$ are aligned on the calendar, not on each
series' first observation, or a common factor becomes invisible
(Section~\ref{sec:intermediate}). All of these rules are inactive
on well-behaved balanced data, so synthetic thresholds transfer
unchanged. Constants and pseudo-code are in
Appendix~\ref{app:recipe}.

\subsection{Theoretical Motivation}
\label{sec:theory}

Three results under a heterogeneous linear-Gaussian VAR, stated
in Appendix~\ref{app:proofs} and proved in the supplement,
motivate the regime structure: the pooled estimator converges to
a covariance-weighted average of unit dynamics, in general neither
any unit's truth nor the prior mean
(Proposition~\ref{thm:consistency}); shrinkage with known scale
strictly dominates both the per-unit and the pooled estimator
whenever \emph{true} dispersion is positive
(Proposition~\ref{thm:oracle}), the gap between true and measured
dispersion being what the correction closes; and a unit-constant
variable whose unit means correlate with the outcome induces a
nonzero pooled coefficient despite a zero within-unit effect
(Proposition~\ref{thm:spurious}). They are motivation for where
each estimator family should help, not guarantees about the
neural instrument.

\section{Synthetic Validation}
\label{sec:synth}

The validation design separates calibration from evaluation
completely: thresholds are derived once, on a calibration set,
and every number reported against them comes from held-out
replications or held-out conditions generated from disjoint seed
streams. Four data-generating cells realize the $2{\times}2$: a
homogeneous independent cell (A), heterogeneous independent (B),
homogeneous with a common AR(1) factor (C), and heterogeneous
with factor (D). Heterogeneity perturbs the nonzero entries of a
shared stable graph with scale $\hetscale$; the base
configuration uses $N{=}5$, $C{=}50$, $\Tc{=}40$, and a mild
$\tanh$ nonlinearity. Because the perturbation scale is known,
the ground-truth value of the dispersion index is computable per
replication, which the first experiment exploits.

\subsection{Generalization Across Series Length}
\label{sec:truth}

\begin{figure}[t]
\centering
\includegraphics[width=\linewidth]{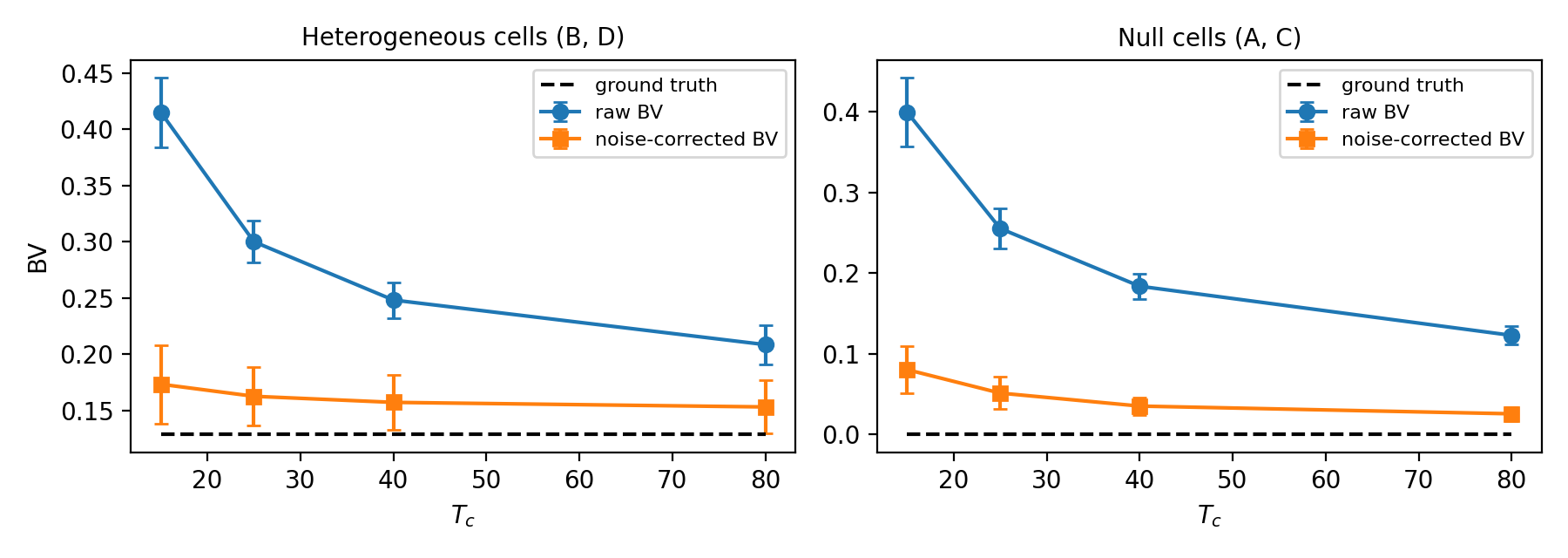}
\caption{Raw versus noise-corrected $\BV$ across $\Tc$ under
fixed true dispersion (dashed: ground truth). Left:
heterogeneous cells (truth $0.129$); right: null cells (truth
$0$). The raw index doubles as $\Tc$ falls from 80 to 15; the
corrected index is flat.
}
\label{fig:truth}
\end{figure}

Figure~\ref{fig:truth} shows the central pathology against ground
truth. In the heterogeneous cells, with truth fixed at $0.129$,
the raw index reads $0.415$ at $\Tc{=}15$ and $0.208$ at
$\Tc{=}80$, a factor-of-two drift attributable entirely to
estimation noise; the corrected index reads $0.173$ to $0.153$
over the same range, flat, with a residual positive offset from
the truncation bias and the mild nonlinearity of the generating
process. In the null cells the raw index reads $0.400$ at
$\Tc{=}15$ where the truth is zero; the corrected index reads
$0.080$, decaying to $0.026$ at $\Tc{=}80$.

\subsection{Task 1: Held-Out Recovery of the Generating Regime}
\label{sec:heldout}

Thresholds are the medians of each statistic over all pooled
calibration replications of the four cells at the base geometry:
$\BVnc = 0.081$ and $\CRCnc = 0.080$ (raw-recipe counterparts
$0.217$ and $0.183$). With balanced cells the pooled median targets a point in the
gap between the two regimes on each axis; the rule and the
resulting thresholds were fixed before any held-out condition was
generated or scored. The rule is deliberately simple and has a documented
fragility: under bootstrap resampling of the calibration set the
median can escape the inter-regime gap (threshold interval
$[0.047, 0.129]$ for $\BVnc$), moving held-out accuracy across
$[0.73, 0.95]$; any in-gap threshold performs equivalently, but
the pooled median estimates such a point with variability. The
protocol treats the calibration rule as part of the method.
Every condition is held out: fresh replications at the base
geometry from a disjoint seed stream, series-length shifts
($\Tc \in \{15, 25, 80\}$), cross-section shifts ($C \in \{25,
100\}$), a dimension shift ($N{=}8$), and a functional-form shift
that raises the nonlinearity scale fourfold; 200 replications per
condition, 1,600 in all (per-condition table in the supplement).

Overall held-out accuracy is 95.6\% for the corrected recipe
against 77.2\% for the raw (condition-stratified bootstrap 95\%
CIs $[94.6, 96.4]$ and $[75.6, 78.8]$). The corrected recipe
scores 0.95--1.00 on every condition except $\Tc{=}15$ (0.72);
the raw recipe collapses under series-length shift exactly as
Equation~\eqref{eq:decomp} predicts, to 0.64, 0.50, and 0.25 at
$\Tc = 80, 25, 15$, the last below the trivial single-cell
strategy, because the noise term pushes every panel over the
heterogeneity threshold. This gap is the motivation for the
correction, not the headline of the task: the series-length
conditions are discriminating by construction, and any diagnostic
that confounds dispersion with sampling noise reproduces the raw
collapse there. The informative comparison is among corrected
methods, which Table~\ref{tab:leaderboard} provides. These labels
are generating-regime properties; whether the recommended
estimator also wins empirically is a distinct question, addressed
on the outcome task of Section~\ref{sec:suffstat} and the real
panels of Section~\ref{sec:vdem}.

Table~\ref{tab:leaderboard} places three established statistics
on the same task, computed from the same per-unit estimates.
Precision-weighted DerSimonian--Laird and REML are calibrated by
our rule; both improve greatly on the raw index and both trail the
unweighted moment correction, with non-overlapping stratified
intervals and the separation concentrated at the shortest series
($\Tc{=}15$: 0.485 and 0.480 against 0.720), a reading consistent
with precision weights amplifying sampling-variance
misspecification where variances are largest, though we flag this
interpretation as plausible rather than established. The Pesaran--Yamagata statistic~\cite{pesaran2008} enters under
two decision rules fixed before running. Under its native rule, a
Bonferroni test at the 5\% level across equations, it scores 0.710
overall and 0.48 at $\Tc{=}15$: the test's validity for dynamic
models requires the number of units not to be large relative to
$\Tc$, and our short-series cells (50 units at $\Tc{=}15$) violate
that condition. Run through our calibration protocol instead, the
same statistic is the strongest detector on the suite: 0.992
overall, 0.950 at $\Tc{=}15$, 0.999 on the heterogeneity axis.
This is as it should be, since a statistic standardized under the
null has the length dependence our correction removes already
standardized away. It leads the Task~1 leaderboard, and it
detects heterogeneity without measuring it: no between-unit
variance, no noise floor, no signal-to-noise ratio, so it cannot
produce the decomposition of Section~\ref{sec:vdem} or the outcome
prediction of Section~\ref{sec:suffstat}. The benchmark thus
discriminates among methods and localizes their failure modes.

\begin{table}[t]
\caption{Task 1 leaderboard: held-out accuracy by method
(4-class with stratified bootstrap 95\% CI where computed; the
$\Tc{=}15$ condition; binary heterogeneity axis). All methods
share $\CRCnc$ for the dependence axis. PY: Pesaran--Yamagata,
under its native decision rule and under this paper's calibration
rule.
}
\label{tab:leaderboard}
\small
\setlength{\tabcolsep}{4pt}
\begin{tabular}{lccc}
\toprule
Method & 4-class [CI] & $\Tc{=}15$ & Het.\ axis \\
\midrule
Raw index        & 0.772 [.755,\,.789] & 0.250 & 0.804 \\
PY, native rule  & 0.710 \phantom{[.755,\,.789]} & 0.480 & 0.713 \\
Weighted DL      & 0.919 [.908,\,.929] & 0.485 & 0.922 \\
REML             & 0.908 [.897,\,.919] & 0.480 & 0.911 \\
Moment (ours)    & 0.956 [.946,\,.964] & 0.720 & 0.960 \\
PY, calibrated   & 0.992 \phantom{[.755,\,.789]} & 0.950 & 0.999 \\
\bottomrule
\end{tabular}
\end{table}
At $\Tc{=}15$ the corrected recipe's errors have a single
signature: null cells misread as heterogeneous (A${\to}$B in
21/50 replications, C${\to}$D in 25/50), never the reverse
(per-cell accuracies in the supplement). The mechanism is the truncation bias of
Section~\ref{sec:corrected}: under the null its magnitude scales
with the sampling variance, so the null distribution of $\BVnc$
widens into a threshold calibrated at $\Tc{=}40$. This is a
detection limit of the corrected index at very short series, not
a failure of the correction, and when the diagnostic gates
estimator choice it is the safer direction in which to fail; a
null-standardized statistic such as Pesaran--Yamagata avoids it at
the price of yielding no effect size.

\subsection{Intermediate Regimes, the Detection Floor, and
Unbalanced Lengths}
\label{sec:intermediate}

Conditions between the cells behave as boundary cases should.
With heterogeneity at $\hetscale = 0.05$ (a fifth of the cell-B
level), all replications classify as homogeneous; at $\hetscale =
0.125$, replications split 64/36 between the heterogeneous and
homogeneous calls with mean $\BVnc = 0.085$ straddling the 0.081
threshold. A half-strength common factor is not detected
($\CRCnc = 0.059$ against the 0.080 threshold): the corrected
dependence index has a detection floor for weak factor
structure, recorded in Section~\ref{sec:limits}.

A further held-out condition draws each unit's length
uniformly from 15 to 80 periods with all units ending on the same
date (200 panels, frozen thresholds). The heterogeneity axis is
fully robust: every panel is classified correctly on it. The
dependence axis exposes a design choice. If residual pairs are
aligned at the front of each series, the factor cells fail
completely: when units end together but differ in length, front
alignment pairs observations from different dates, so the common
factor becomes invisible. In the factor cells $\CRCnc$ reads 0.046
under front alignment, below the 0.080 threshold, but 0.173 when
pairs are aligned on the calendar; the null cells read 0.044
either way. Aligned on the calendar, with nothing else changed,
the condition scores 0.970. Calendar alignment is therefore part
of the recipe, and Section~\ref{sec:vdemdiag} applies it to the
democracy panel, which has the same structure.

\section{Two Real Panels}
\label{sec:vdem}

Two real panels anchor the benchmark, and the diagnostic reads
them in opposite cells: a long-running political-science panel on
which hierarchical estimation is known to fail in one region, and
a panel of daily equity-index volatility on which Section~\ref{sec:rv} tests the diagnostic's reading against
held-out forecasting with the same frozen estimators.

The Varieties of Democracy (V-Dem) panel, 1900--2007, comprises 134
countries and ten institutional and economic indicators selected
from \citet{coppedge2017} as proximate, similar-intensity, and
outcome variables for democratic development
(Appendix~\ref{app:panel}). Series lengths range from 15 to 92
years. For
estimator evaluation, the last five years of each country with
$\Tc \geq 20$ are held out (112 of 134 countries), and all
training is repeated across three random seeds; diagnostics are
computed on the training portion of all countries passing the
recipe's degrees-of-freedom floor (132 of 134; the floor excludes
the Democratic Republic of the Congo and the Czech Republic). We
partition the panel into OECD members (as of 2007), Sub-Saharan
Africa, and the remainder; the partition proxies structural
similarity to the pooled dynamics and, as it turns out, series
length.

\subsection{Signal and Noise by Region}
\label{sec:vdemdiag}

\begin{table}[t]
\caption{Canonical diagnostics by region, with 95\% intervals
from a stratified country bootstrap (5,000 draws; dispersion
quantities) and a delete-one-country jackknife standard error
($\CRCnc$, computed on calendar-aligned residual pairs). $\bar\Tc$
is the mean training-series length of included units.
}
\label{tab:vdem}
\footnotesize
\setlength{\tabcolsep}{2.4pt}
\begin{tabular}{lrrrrrr}
\toprule
Region & $C$ & $\bar\Tc$ & raw $\BV$ & floor [CI] & $\BVnc$ [CI] &
$\CRCnc$ (SE) \\
\midrule
Full panel & 132 & 48.9 & .585 & .365 [.34,\,.39] & .441 [.36,\,.47] & .060 (.002)\\
OECD       &  28 & 81.3 & .370 & .247 [.20,\,.29] & .259 [.18,\,.28] & .072 (.014)\\
Non-OECD non-SSA & 69 & 43.6 & .610 & .372 [.33,\,.40] & .457 [.33,\,.50] & .061 (.003)\\
Sub-Saharan Africa & 35 & 33.5 & .601 & .404 [.35,\,.44] & .416 [.30,\,.44] & .070 (.007)\\
\bottomrule
\end{tabular}
\end{table}

Three findings follow from Table~\ref{tab:vdem} (the
decomposition is plotted by region in the supplement). First, the panel is unambiguously in
the hierarchical regime: every region's $\BVnc$ exceeds the
transferred threshold by a factor of three to five, and every
interval lies far above it (the intervals are asymmetric, the
expected downward finite-sample bias of resampling units for a
variance-type statistic, reported unadjusted). Second, corrected residual
dependence falls below its threshold in every group, but not
equally. The values are computed on calendar-aligned pairs
(Section~\ref{sec:intermediate}); front-aligned values (0.044 to
0.049) understated dependence because countries enter the panel
in different years and end together. The full panel and the non-OECD
group sit eight and six jackknife standard errors below the 0.080
threshold; the OECD and SSA are within two. So demeaning is not
indicated at the panel level, the two smaller groups are the
borderline case rule~(1) of Section~\ref{sec:guidance} addresses,
and because all four values sit at or above the level where a
half-strength factor goes undetected (0.059), the supported
reading is \emph{not indicated}, not \emph{dependence absent}.
Third, and centrally: under the raw recipe, Sub-Saharan Africa
ties with the non-OECD remainder at the top of the dispersion
ranking (difference $-0.008$, interval $[-0.120, 0.095]$), which
invites the conclusion that hierarchical estimation fails there
because the region is the most heterogeneous. The corrected
analysis removes the basis for that conclusion. SSA has the
highest noise floor of any region (0.404), consistent with the
shortest mean series (33.5 years); its corrected dispersion
(0.416) is indistinguishable from the non-OECD remainder's
(difference $-0.040$, interval $[-0.150, 0.071]$); and the
contrast fixed in advance, SSA's floor against the OECD's, is
clearly positive ($+0.156$, $[0.092, 0.217]$), though not
distinguishable from the non-OECD group's ($+0.031$,
$[-0.026, 0.084]$). The accurate statement is narrower than
``too heterogeneous becomes too noisy'': heterogeneity does not
distinguish the failing region; what distinguishes it is the
shortest series. We do not claim a regional ordering of true
dispersion (Section~\ref{sec:limits}).

The variance plug-in is a sensitivity, not a free choice.
Replacing the least-squares sampling variance inside the floor
with a Newey--West estimate at lag 2, entry set held fixed, lowers
the floor in every group (SSA 0.404 to 0.303; OECD 0.247 to 0.235)
and raises $\BVnc$ correspondingly; the regional ordering of
floors and every group's cell are unchanged. The gap is largest
where series are short, which is also where truncated-kernel
estimators are least reliable, so the comparison does not
adjudicate which plug-in is closer to the truth (full table in the
supplement).

\subsection{Hierarchy Benefit by Region}
\label{sec:vdemoutcome}

The empirical outcome the diagnostic must be judged against is the
held-out MSE gap of H-NAVAR versus Pool~B and the per-country win
rate, pooled over three seeds: OECD $-0.095$ and 0.964 ($n{=}84$
country-seed observations), non-OECD remainder $-0.035$ and
0.782 ($n{=}147$), Sub-Saharan Africa $+0.007$ and 0.533
($n{=}105$). The marginal value of the deltas is decisive in the
OECD, modest in the non-OECD remainder, and absent in SSA, where
full H-NAVAR ties its own pool layer. Set against
Table~\ref{tab:vdem}, the pattern is sharp: three regions
of comparable corrected heterogeneity, ordered by series length,
are ordered identically in hierarchy benefit. The failure regime
is a length phenomenon, not a heterogeneity phenomenon. Which
length phenomenon is the subject of Section~\ref{sec:failure}.
The prediction-selection decision of Section~\ref{sec:poolab} has
a different answer on this panel: the standalone pooled model
(Pool~A) outperforms full H-NAVAR on absolute MSE
(Appendix~\ref{app:tables}, Table~\ref{tab:fiveest}), so a
practitioner whose sole goal is prediction should pool. The
diagnostic's value for prediction-selection is not established on
this panel.

\subsection{A Second Panel: Realized Volatility}
\label{sec:rv}

The second panel is daily realized volatility for eight
international equity indices (S\&P~500, DAX, CAC~40, FTSE~100,
OMX Stockholm, Nikkei~225, KOSPI, Hang Seng), 2,615 trading days
per series, from \citet{son2023}, log-transformed before any
diagnostic was run; with one variable per unit the diagnostic
reduces to the cross-market dispersion of one autoregressive
coefficient. Thresholds were recalibrated at the panel's own
geometry on 200 seeded synthetic panels, as rule~(3) of
Section~\ref{sec:guidance} prescribes. The reading is the opposite
cell from V-Dem. Corrected dispersion is 0.030 (delete-one
jackknife SE 0.005) against a matched threshold of 0.089, twelve
standard errors below it; the raw index is 0.032 beside it, as the
decomposition predicts at this length, so the panel tests the
recipe on a second domain, not the short-series correction. The
dependence index is 0.308 against 0.137 (SE 0.072), 2.4 standard
errors above it: cell C, pool and demean, consistent with
near-homogeneous volatility persistence across markets and a
global volatility factor.

We fixed the prediction before any estimator was fit: pooled estimation with demeaning should
dominate unit-specific deviations. The test fits the four
estimator families of Section~\ref{sec:poolab} with the frozen
implementation, unmodified, on the panel as is (``raw'') and on
the cross-sectionally demeaned panel (the mean across the eight
indices at each date removed). The last 10\% of each series (262 days) is held
out and never trained on; evaluation is rolling one-step-ahead
forecasting with frozen parameters and observed lagged inputs, as
on V-Dem. Demeaned forecasts are returned to the original scale by
adding a forecast of the common mean from its own lags, so every
MSE in Table~\ref{tab:rv} is on the same log-volatility scale.
Three seeds; intervals are 95\% percentile intervals from a
synchronized moving-block bootstrap over holdout dates (10,000
draws, block length 16; the same blocks for every unit, seed, and
arm, preserving serial and cross-index dependence). Protocol
details are in Appendix~\ref{app:hyperparams}.

\begin{table}[t]
\caption{Second panel: held-out one-step MSE on the log-volatility
scale (mean over eight indices and three seeds) and the learned
scale $\tau^2$, by estimator family and input scale. The
contrast table with bootstrap intervals is in the supplement.
}
\label{tab:rv}
\small
\setlength{\tabcolsep}{4pt}
\begin{tabular}{lrrrrr}
\toprule
Input & Pool~A & Pool~B & H-NAVAR & Cold & $\tau^2$ \\
\midrule
Raw      & 0.0886 & 0.1055 & 0.0916 & 0.0882 & 2.06 \\
Demeaned & 0.0821 & 0.0843 & 0.0826 & 0.0840 & 1.10 \\
\bottomrule
\end{tabular}
\end{table}

The headline of the prediction holds, with one qualification, and
one of its sub-criteria fails in an informative way
(Table~\ref{tab:rv}). Demeaning is the decision that matters:
demeaned Pool~A is the best of the eight arms and beats raw
Pool~A, raw H-NAVAR, and raw cold-start by 7 to 10 percent of MSE
($-0.0065$, interval $[-0.0090, -0.0035]$; $-0.0095$,
$[-0.0143, -0.0036]$; $-0.0061$, $[-0.0088, -0.0030]$), with
intervals excluding zero at every block length tested (5, 16,
30). Given demeaning, the standalone pool is at least as good as
every alternative; its lead over H-NAVAR is indistinguishable from
zero ($-0.0005$, $[-0.0018, +0.0011]$), and its leads over
cold-start ($-0.0019$) and Pool~B ($-0.0022$) exclude zero only at
the shortest block length, so ``dominates'' is not supported among
the demeaned families and ``hierarchy adds nothing'' is. The
sub-criterion that fails is the decomposition decision itself.
Against its own pool, H-NAVAR wins reliably on the raw panel
($-0.0140$, $[-0.0206, -0.0052]$, win rate 0.71) and, more
narrowly but at every block length, on the demeaned panel
($-0.0016$, $[-0.0030, -0.0003]$, win rate 0.375: the mean gain
comes from a minority of indices). Yet H-NAVAR never passes
the standalone pool. The deltas recover what the joint fit's pool
loses and no more. The mechanism is visible in the learned scale:
$\tau^2$ is 2.06 on the raw panel and 1.10 after demeaning. With
the common factor left in the data, the deltas absorb
factor-driven variation and the estimator's own heterogeneity
estimate doubles, the same misattribution the diagnostic exists to
catch (Section~\ref{sec:tauinflation}). Oracle rows in the released artifacts (realized rather than
forecast common mean added back) show that most of the remaining
error is the common factor's own one-day-ahead unpredictability.
The outcome is reported as found, including the failed
sub-criterion.

\section{The Failure Regime: An Elimination Study}
\label{sec:failure}

The democracy panel left a question the diagnostic does not answer
by itself: why hierarchy fails to help in its shortest-series
region when corrected heterogeneity there is unremarkable. Two
mechanisms are natural candidates. The first is short series per
se: with $\bar\Tc = 33$, per-unit
deltas may simply be unlearnable. The second is shared-prior
conflict: the V-Dem model is fit jointly across the full panel
with one shared $\tau^2$, learned predominantly from the units
that contribute the most windows; a scale calibrated to what
long-series regions support could under-shrink the deltas of
short-series regions. We test both in controlled, paired simulation; neither
reproduces the failure at the effect sizes the designs can
detect.

\subsection{Candidate 1: Short Series Per Se}
\label{sec:cand1}

A length--heterogeneity sweep fits the four estimator families on
homogeneous-length panels over $\Tc \in \{15, 25, 40, 80, 150\}$
and heterogeneity scales spanning a twentyfold range, eight
replications per cell (Appendix~\ref{app:sweep}); every panel was
regenerated exactly from its condition seed and re-diagnosed, so
estimator outcomes and corrected diagnostics are joined per
replication. The result does not reproduce the failure: at high
heterogeneity the hierarchy nets a win at \emph{every} length,
including the most adverse cell ($\Tc{=}15$: win rate 0.625, mean
gap $-0.050$), with degradation but no reversal; at low and
moderate heterogeneity it loses at every length, as it should.
Short series weaken the benefit; they do not produce the SSA tie.

\subsection{A Calibrated Sufficiency Statistic}
\label{sec:suffstat}

Joining outcomes with corrected diagnostics permits calibrating a
\emph{sufficiency} statistic for when hierarchy pays, on
observables alone. Among the candidates $\BVnc$,
$\Tc \cdot \BVnc$, $\SNR$, and $\Tc \cdot \SNR$, the best
single-threshold separator of hierarchy wins is $\SNR$ (balanced
accuracy 0.867, AUC 0.904, threshold 0.449), with the natural
reading that deltas are learnable when true dispersion is a
sufficient fraction of per-unit estimation noise. Because
selecting among four candidates on the scoring replications risks
selection optimism, we audit by split-half: selecting on
replications 0--3 and evaluating on 4--7 (and the reverse), $\SNR$
is re-selected in both halves with evaluation-half AUC 0.933 and
0.882, bracketing the full-sample value; the protocol requires
this audit of any entry that selects among candidates.
As an external baseline of a different kind, we evaluate a
cross-validation-based linear selector: per panel, fit a pooled
ridge linear VAR and per-unit empirical-Bayes-shrunk linear
coefficients on the units' earlier windows, and score the
validation-MSE margin between them. Against the realized neural
outcomes it reaches AUC 0.827, balanced accuracy 0.831
(split-half AUCs 0.860/0.799), behind the pre-fit statistic. In a
paired bootstrap over the 120 independently seeded replications
(10,000 draws), $\SNR$ reaches AUC 0.904 (interval 0.837 to
0.959), the selector 0.827 (0.740 to 0.904), and their paired
difference of $+0.077$ has interval 0.014 to 0.149, which excludes
zero: fitting cheap linear proxies does not dominate reading the
corrected diagnostics.

Task 2's target is tied to one estimator family, so we add a
second: for every sweep panel, two linear models fit on the first
90\% of each unit's series, one pooled and one with per-unit
empirical-Bayes shrinkage, labeled by which predicted better on
the same held-out 10\%. The classes are of similar size (the
shrunk model wins 40.8\% of panels; the neural label, 43.3\%), and
the linear label is related to the neural one without duplicating
it (agreement on 99 of 120 panels, $\phi = 0.64$). Scoring four statistics against both targets (full leaderboard
in the supplement), $\SNR$ predicts the linear label at AUC 0.910 (interval
0.835 to 0.969), essentially its 0.904 on the neural label, so the
statistic is not specific to one estimator family; this is not
evidence of transfer across panels. Two entries need a caution. The cross-validated margin's 0.963 on
the linear target is close to tautological (a linear-model
quantity predicting a linear-model outcome), so its informative
number is the cross-family 0.827; $\BVnc$ alone scores 0.828 and
0.718. And the length-weighted $\Tc \cdot \SNR$, which the
real-panel guidance below relies on, predicts the neural outcome
worse than plain $\SNR$ (0.787 against 0.904; 0.908 on the linear
target): across the sweep's panels length is a controlled design
variable, whereas within one panel whose series run from 15 to 92
years, length differences carry most of the information. The
statistic that holds up across both families is $\SNR$.

Transferred to the democracy panel, the absolute threshold fails:
all three regions clear it ($\SNR$ between 1.03 and 1.23),
including SSA. The ordinal statistic does not fail. $\Tc \cdot
\SNR$ orders the regions 85.1, 53.4, 34.5 (OECD, non-OECD
remainder, SSA): exactly the ordering of empirical win rates
0.964, 0.782, 0.533 of Section~\ref{sec:vdemoutcome}; $\Tc \cdot
\BVnc$ produces the same ranking. We therefore recommend the
statistic ordinally: within a panel, the group with the lowest
$\Tc \cdot \SNR$ is the caution flag for hierarchical estimation,
while absolute thresholds remain bound to the geometry they were
calibrated on. Two caveats bound the ordinal claim: with only
three regions, agreement in ranking is consistent with any
monotone length-driven mechanism and is presented as practical
guidance, not validated transfer; and the statistic's separation
on the sweep (AUC 0.904 for $\SNR$) is the quantitative evidence,
with the real-panel ranking as an out-of-domain consistency check
(sweep plane with the regions overlaid: supplement).

\subsection{Candidate 2: Shared-Prior Conflict}
\label{sec:cand2}

The second candidate requires mixed-length panels, which the
sweep never contains. The mixed-panel study uses a paired design:
per replication, one shared graph and thirty unit-specific
coefficient matrices are drawn at the high heterogeneity level,
and four arms are fit on the \emph{same} units, a mixed panel (ten
units each at $\Tc = 80, 40, 25$, one joint fit, one shared
$\tau^2$) and three homogeneous controls (all thirty units at each
length). Since the mixed panel contains \emph{more} data than the
homogeneous $\Tc{=}25$ control, the confound direction is
conservative. Eight replications; the primary contrast is the
per-block gap inside the mixed panel minus the same block's gap in
its control (Appendix~\ref{app:hyperparams}; per-arm table and
figure in the supplement). The contrast is null in every block:
for the short block the paired difference is $-0.066$ (SD 0.26,
$t = -0.72$, positive in 5 of 8 replications), and the mid and
long blocks read $+0.030$ and $+0.026$. With eight paired
replications the design has 80\% power only for contrasts of
about $0.30$ held-out MSE, so smaller shared-prior penalties
remain compatible with the data; what the result establishes is
that no penalty near the scale of the observed homogeneous-panel
effects (gaps of $0.05$--$0.13$) appears.

\subsection{Noise Inflation Inside the Estimator}
\label{sec:tauinflation}

The mixed-panel study yields one positive finding. Across the
homogeneous arms, the learned empirical-Bayes scale orders
$\tau^2 = 0.881, 0.828, 0.777$ at $\Tc = 25, 40, 80$, and the
deviations the estimator actually fits grow with it
($|\delta| = 0.258, 0.206, 0.156$); under
identical true dispersion, the estimator's own heterogeneity
estimate inflates as series shorten, mirroring the raw-index
pathology of Section~\ref{sec:rawdiag}. The reading is direct:
fitted deltas at short $\Tc$ absorb estimation noise, and a scale
learned from fitted dispersion tracks fitted, not true,
dispersion. The mixed panel, which contains all three lengths, learns a
single intermediate scale (0.824): the shared prior averages the
inflation rather than resolving it. The second real panel adds
the dependence-axis instance: with a common factor left in the
data $\tau^2$ is 2.06, and removing the factor halves it to 1.10
(Section~\ref{sec:rv}), because the deltas had been fitting
factor-driven variation as unit-specific structure. The pathology
this paper corrects outside the model is present inside it, on
both axes; a moment correction on the learned scale itself is a
natural next step we do not pursue here.

\subsection{Residual Mechanisms}
\label{sec:remains}

The elimination narrows the mechanism without naming it. Short
homogeneous series degrade but do not reverse the hierarchy
benefit; a shared prior across mixed lengths costs the short
block nothing detectable; and true heterogeneity does not
distinguish the failing region. What the simulations do not carry,
and the democracy panel does, are binary and near-constant
variables, nonstationarity, and unbalanced lengths \emph{within}
regions on the estimator side; the held-out final years of the
Sub-Saharan series (the democratization wave of the 1990s--2000s)
plausibly differ from the training decades in ways stationary
generating processes cannot express. These remain open; Sections~\ref{sec:suffstat}
and~\ref{sec:guidance} are the practical guidance meanwhile.

\section{The Benchmark and Released Artifacts}
\label{sec:benchmark}

\subsection{Components}

Four artifacts accompany the paper: (i)~the \emph{diagnostic
library}, the canonical recipe of Section~\ref{sec:recipe},
NumPy-only, returning $\BVnc$, the noise floor, $\CRCnc$ on
calendar-aligned pairs with its jackknife standard error, raw
counterparts, and per-unit exclusion reports; (ii)~the
\emph{validation suite}, the four-regime generator family with
the calibration/held-out protocol of Section~\ref{sec:synth};
(iii)~the \emph{frozen sweep} of Section~\ref{sec:cand1} with
per-replication estimator outcomes and a verifier that
regenerates every panel from its seed and checks draw-exactness
before any new computation is trusted; (iv)~\emph{per-replication
outputs} behind every number and figure, including the
second-panel runs with their per-date losses. Every script first reproduces the canonical
values it builds on and aborts on mismatch. The diagnostic
library and validation suite need only NumPy,
pandas, and Matplotlib (PyTorch for the estimator studies), and
runtimes range from minutes on CPU to under an hour on one T4 GPU.
The volatility series are not redistributed; their provenance is
documented.

\subsection{Using the Suite as a Benchmark}

The validation suite doubles as a benchmark for \emph{any}
pre-fit panel diagnostic: a candidate is calibrated on the
calibration stream by whatever rule it specifies, then scored on
the held-out conditions of Section~\ref{sec:heldout}. \emph{Task 1
(regime recovery)} classifies the generating regime, scored per
condition. \emph{Task 2 (outcome prediction)} predicts, from
pre-fit statistics alone, whether hierarchy beats its pool on
held-out MSE, scored by AUC against the realized outcomes of the
frozen sweep for two estimator families
(Section~\ref{sec:suffstat}). The raw and corrected recipes are
the first two entries on both tasks; the series-length conditions
are, by construction, the discriminating ones for Task 1. External
entries evaluated here: precision-weighted DerSimonian--Laird,
REML, and Pesaran--Yamagata under two decision rules on Task 1
(Table~\ref{tab:leaderboard}), and a cross-validation-based
linear selector on Task 2. That the Task 1 leaderboard is led by
a 2008 econometric statistic recalibrated by our rule is the
benchmark doing its job. Further entries the protocol accepts
include Cochran-type statistics, Hausman-style tests, and
information-criterion selection; each supplies per-panel
statistics and a calibration rule. The benchmark card
is Appendix~\ref{app:card}.

\subsection{Representativeness of the Synthetic Suite}

The suite brackets the democracy panel on the axes the paper
argues matter: signal-to-noise ratio (sweep condition means
$0.23$--$1.97$ against the panel's regional $1.03$--$1.23$),
series length ($15$--$150$ against $33.5$--$81.3$), and
cross-section size ($20$--$100$ against $28$--$69$); it
under-spans the panel in dispersion level (synthetic $\BVnc$
reaches about $0.17$ where the regions sit at $0.26$--$0.46$, with
correspondingly lower noise floors) and dimensionality ($N \in
\{5, 8\}$ against $10$). The suite varies length, cross-section
size, dimension, heterogeneity, factor strength, nonlinearity,
and unbalanced lengths with a shared calendar end; it does not yet
cover missingness, structural breaks, heavy-tailed or
heteroskedastic innovations, unit-specific residual variances, or
varying graph topologies. The second real panel sits outside the
suite's geometry entirely, which is why Section~\ref{sec:rv}
recalibrates rather than transfers. Binary and near-constant
variables and nonstationarity, which the generators do not carry,
are the remaining failure-regime candidates of
Section~\ref{sec:remains}.

\subsection{Practitioner Guidance}
\label{sec:guidance}

The limitations below say where the diagnostic is unreliable; this
subsection says what to do there, in rules the benchmark card
mirrors. (1)~\emph{Borderline dependence.} The demeaning decision
is binary in the recipe, while intermediate regimes exist. When
$\CRCnc$ falls within about two jackknife standard errors of its
threshold, do not let the binary decide: fit both specifications and compare
them on held-out prediction, as Task 2 does, with partial or
factor-augmented demeaning as the natural candidates in that band;
the democracy panel's OECD and SSA groups are in the band, the
volatility panel clears it at 2.4 standard errors.
(2)~\emph{Degenerate variables.} Report the exclusion table the
recipe emits and treat entries estimable in fewer than five units
as unmeasured, not as zero. (3)~\emph{Panels outside the released
geometries.} Compare groups ordinally within the panel, where the
lowest $\Tc \cdot \SNR$ is the caution flag, or recalibrate on
the released generators at the panel's own geometry (minutes of
CPU time); use $\SNR$ rather than dispersion alone when
the question is whether hierarchy will pay. (4)~\emph{Unbalanced
lengths.} The heterogeneity axis works as is; compute $\CRCnc$ on
calendar-aligned pairs whenever units share a calendar end
(Section~\ref{sec:intermediate}).

\section{Limitations and Ethical Considerations}
\label{sec:limits}

Eight limitations bound the claims. First, the truncation
in~\eqref{eq:dl} gives $\BVnc$ a positive bias near the null that
scales with sampling variance, producing the detection limit of
Section~\ref{sec:heldout} with one-sided false positives; a
$\Tc$-aware second-order correction is out of scope. Second,
absolute sufficiency thresholds are bound to the geometry of their
calibration; only ordinal use transferred to the democracy panel,
and the volatility panel required recalibration. Third, the
corrected dependence index has a detection floor for weak factor
structure and treats the demeaning decision as binary; rule~(1)
of Section~\ref{sec:guidance} is the operational response, not a
resolution. Fourth, the failure-regime mechanism is narrowed by
elimination, not identified. Fifth, the intervals of
Table~\ref{tab:vdem} come from a country bootstrap whose downward
finite-sample bias we report rather than correct; they support
the two contrasts fixed in advance and not a regional ordering of
true dispersion. Sixth, the plug-in uses least-squares sampling
variances; we expected these to be optimistic under serial
correlation, the Newey--West sensitivity found the opposite
direction with no change to any cell or ordering, and we
do not read that comparison as settling which plug-in is closer
to the truth where truncated-kernel estimators are themselves
least reliable. Seventh, the $\CRCnc$ null is a large-sample
approximation. Eighth, two real panels are two: the volatility
panel does not exercise the short-series correction, and its
estimator intervals quantify date-sampling uncertainty given
three training seeds, not variability over the underlying
financial process. Task 1's labels are generator properties, not
estimator outcomes; Task 2 addresses outcomes on the sweep's grid.
From the instrument: the generators guarantee shared causal-graph
support across units, H-NAVAR imposes no contemporaneous
acyclicity constraint, and identification of $\tau^2$ relies on
cross-unit variation.

\subsection{Ethical Considerations and Licensing}

The empirical component draws on the Varieties of Democracy
dataset~\cite{coppedge2017,coppedge2020vdem}, a public resource
of expert-coded institutional indicators observed at the
country--year level; it contains no personal data and involved
no human subjects. Because the domain is politically sensitive,
we state the bound explicitly: the analysis is descriptive and
retrospective and supports no policy prescription. The synthetic component is
generated from documented seeds; code and artifacts are released
under the MIT license.

\section{Conclusion}
\label{sec:conclusion}

Heterogeneity measurements in panel time series are
noise-inflated at short series lengths, and the inflation is
first-order: it doubles the raw index under a fixed truth and, on
a real panel, manufactures the conclusion that the shortest-series
region is the most heterogeneous one. The paper's contributions
are: (1)~a calibrated effect-size diagnostic in the Swamy lineage
with a recipe that survives the degeneracies of real panels;
(2)~a held-out protocol on which the correction recovers
generating regimes at 95.6\%, precision-weighted alternatives and
a recalibrated slope-homogeneity test are scored alongside it, and
a pre-fit signal-to-noise statistic predicts realized hierarchy
benefit for two estimator families; (3)~two real panels with
opposite diagnostic readings, the first showing with intervals
that heterogeneity does not distinguish the region where hierarchy
fails to help, the second confirming by held-out forecasting that
demeaning is the decision that matters and hierarchy adds nothing
to pooled estimation; (4)~an elimination study that rules out two
mechanisms at detectable effect sizes and exposes the same noise
inflation inside the estimator's learned scale on both axes; and
(5)~an open benchmark with practitioner rules for its borderline
cases. Measured heterogeneity is not heterogeneity, and the benchmark
is built so that the next correction can be scored against this
one.

\paragraph{\textbf{Reproducibility.}}
Every reported number traces to a named output of one canonical
run. Code, outputs, and the supplementary material are archived at
\url{https://doi.org/10.5281/zenodo.25305962}.

\begin{acks}
This work was supported in part by funding from the Kellogg
Institute for International Studies, the Franco Family Institute
for Liberal Arts and the Public Good, and the Lucy Family
Institute for Data \& Society at the University of Notre Dame.

\textbf{Generative AI Disclosure.} Generative AI (Anthropic
Claude Fable 5.1) was used to assist with writing code for the
experiment notebooks and the verification scripts and to assist
with polishing author-written text. The verification scripts
reproduce the reported values from the shipped artifacts without
any AI involvement. The authors take full responsibility for all
content.
\end{acks}

\bibliographystyle{ACM-Reference-Format}
\bibliography{references}

\appendix

\section{Formal Statements and Proofs}
\label{app:proofs}

Throughout, the DGP is a heterogeneous linear VAR:
$y_{c,t} = A_c y_{c,t-1} + \varepsilon_{c,t}$, where $A_c = A_\pool +
\Delta_c$ with $\Delta_c$ \iid\ across units, mean zero,
$\varepsilon_{c,t} \sim \N(0, \sigma^2 I)$ \iid, and every unit
stationary with spectral radius uniformly bounded below one. Let
$\Gamma_c = \E[\,y_{c,t-1} y_{c,t-1}^\top \mid A_c\,]$ denote unit
$c$'s stationary lag covariance, a deterministic function of
$A_c$. All three results are motivation for the regime structure
the diagnostic targets, under idealized assumptions stated
explicitly; none is a guarantee about the neural instrument.
Proofs are in the supplementary material released with the code.

\begin{proposition}[Pooled pseudo-true limit]
\label{thm:consistency}
Assume in addition finite fourth moments of $y_{c,t}$ uniformly
over the support of $A_c$ and $\E[\Gamma_c] \succ 0$. Let
$\hat{A}_\pool^{(C)}$ be the pooled least-squares estimator on
$C$ units of common length $T$. Then, as $C \to \infty$ with $T$
fixed,
\begin{equation}
  \hat{A}_\pool^{(C)} - A^* = O_p(C^{-1/2}),
  \qquad
  (A^*)^\top = \E[\Gamma_c]^{-1}\,\E[\Gamma_c A_c^\top].
  \label{eq:pseudotrue}
\end{equation}
In general $A^* \neq A_\pool$: the limit is a
covariance-weighted average of the unit dynamics, and since
$\Gamma_c$ depends on $A_c$, the weighting does not cancel the
zero-mean perturbation, i.e.\
$\E[\Gamma_c \Delta_c^\top] \neq 0$ in general. $A^* = A_\pool$
holds under additional conditions, e.g.\ if $\Gamma_c$ is
independent of $\Delta_c$; and $A^* \to A_\pool$ as the
perturbation scale tends to zero, by continuity of
$\Gamma_c$ in $A_c$ on the stationary region.
\end{proposition}

\begin{proposition}[Shrinkage dominance in a normal-means model]
\label{thm:oracle}
Let $\theta_c \sim \N(\mu, \tau^2)$ \iid, and
$\hat\theta_c \mid \theta_c \sim \N(\theta_c, v)$ with $\mu$,
$\tau^2 \geq 0$, and $v > 0$ known. Consider three estimators of
$\theta_c$: the per-unit estimator $\hat\theta_c$, the pooled
estimator $\mu$, and the shrinkage estimator
$\delta_c = \mu + \tfrac{\tau^2}{\tau^2 + v}(\hat\theta_c - \mu)$.
Their risks are
$\E(\hat\theta_c - \theta_c)^2 = v$,
$\E(\mu - \theta_c)^2 = \tau^2$, and
$\E(\delta_c - \theta_c)^2 = \tfrac{\tau^2 v}{\tau^2 + v}$.
Hence $\delta_c$ strictly dominates both alternatives whenever
$\tau^2 > 0$, and its risk equals the pooled risk iff
$\tau^2 = 0$.
\end{proposition}

This scalar proposition is the per-entry idealization of
hierarchical shrinkage with known scale and prior mean; its role
is to identify \emph{true} dispersion $\tau^2$ as the quantity on
which the promise of hierarchy rests.

\begin{proposition}[Unit-constant regressors in pooled
regression]
\label{thm:spurious}
Let $(x_{c,t-1}, z_c, y_{c,t})$ have finite second moments under
the pooled (marginal-over-units) distribution, with $z_c$
constant within units. Suppose the within-unit effect of $z$ on
$y$ is zero, and the pooled partial covariance of $z_c$ and
$y_{c,t}$ given $x_{c,t-1}$ is nonzero (as holds generically when
$z_c$ correlates with unit means of $y$ not fully mediated by
$x_{c,t-1}$). Then the unique population least-squares coefficient
on $z$ in the pooled regression of $y_{c,t}$ on
$(x_{c,t-1}, z_c)$ is nonzero.
\end{proposition}

For a unit-constant regressor all identifying variation is
cross-sectional, so the nonzero coefficient reflects between-unit
prediction, not a temporal effect, which is exactly the hazard for
causal readings of pooled models. Proofs of all three propositions
are in the supplement.

\section{Diagnostic Procedure}
\label{app:recipe}

The canonical recipe, applied identically to synthetic and real
panels. Constants: diagnostic lag order $K_{\mathrm{diag}} = 1$;
degrees-of-freedom floor $5$; information floor
$\mathrm{se}^2_{\max} = 4.0$ on the normalised scale; minimum units
per entry $5$; within-unit variance tolerance $10^{-8}$.

\begin{enumerate}
\item Globally $z$-normalise the stacked training panel (one mean
and standard deviation per variable across all units).
\item Per unit: drop lag columns whose within-unit standard
deviation falls below the variance tolerance; regress the unit's
targets on the retained lag columns plus an intercept; require
residual degrees of freedom $(\Tc - K_{\mathrm{diag}}) -
p_{\mathrm{used}} - 1 \geq 5$, else exclude the unit. Invert
$\mathbf{X}^\top\mathbf{X}$ by Hermitian pseudo-inverse
($\mathrm{rcond} = 10^{-8}$), which guarantees nonnegative
estimated sampling variances on near-singular designs.
\item Per unit and entry: record $\hat\beta_{c,ij}$ and
$\widehat{\mathrm{se}}^2_{c,ij} =
\hat\sigma^2_{c,i}[(\mathbf{X}_c^\top\mathbf{X}_c)^{+}]_{jj}$;
mask entries with $\widehat{\mathrm{se}}^2 > 4.0$.
\item Per entry, over units where the entry is estimable
(requiring at least five): compute the cross-unit variance of
$\hat\beta$, the mean $\widehat{\mathrm{se}}^2$, and
$\hat\tau^2_{ij}$ by Equation~\eqref{eq:dl}. Aggregate to $\BVnc$
and the noise floor by Equation~\eqref{eq:bvnc}.
\item For $\CRCnc$: per unit pair and variable, over the
overlapping window, subtract $\E_0|r| = \sqrt{2/(\pi(T-2))}$ from
the absolute residual correlation and truncate at zero; average.
The overlap is taken on the \emph{calendar}: residuals are paired
by date, never by position from the start of each series. On a
balanced panel the two coincide; when units differ in length and
share a calendar end, front alignment pairs different dates and
hides a common factor (Section~\ref{sec:intermediate}). The
recipe also returns a delete-one-unit jackknife standard error
for $\CRCnc$, used by rule~(1) of Section~\ref{sec:guidance}.
\end{enumerate}

Steps 2--4 include the degeneracy handling that real panels
require; the rules are inactive when every variable varies within
every unit, so synthetic calibration transfers unchanged. On the
democracy panel, 116 of 134 countries have at least one variable
constant within their observation window
(Table~\ref{tab:constants}); plain least squares on the full
design is singular for these units, and near-constant variables
(a single spike year) make it numerically indefinite.

\begin{table}[t]
\caption{Within-window constant variables on the democracy panel
(number of countries for which the variable is constant over the
training window). Variables absent from the table are constant
for at most four countries.
}
\label{tab:constants}
\begin{tabular}{lr}
\toprule
Variable & Countries \\
\midrule
hardpres (binary indicator)       & 80 \\
navco\_viol (binary indicator)     & 73 \\
v2csanmvch\_7 (bounded indicator)  & 43 \\
v2csanmvch\_6 (bounded indicator)  & 23 \\
\bottomrule
\end{tabular}
\end{table}

\section{Instrument Details and Hyperparameters}
\label{app:hyperparams}

\paragraph{Loss.} The H-NAVAR training loss combines
reconstruction, the hierarchical penalty, $\ell_1$ sparsity on
pool and delta contributions, and a weak Gaussian prior on
$\log\tau^2$:
\begin{align}
  \mathcal{L}
   ={}& \frac{1}{C} \sum_{c=1}^C
   \mathrm{MSE}\bigl(f_\pool + \delta_c, y_c\bigr)
   + \frac{1}{C} \sum_{c=1}^C
        \frac{1}{\tau^2}\, \E_x \bigl[\|\delta_c(x)\|_F^2\bigr]
   \nonumber\\
   &+ \lambda_\pool \|f_{\pool, \mathrm{od}}\|_1
   + \lambda_\delta \overline{\|\delta_{c, \mathrm{od}}\|}_1
   + \lambda_\tau (\log \tau^2 - m_\tau)^2,
  \label{eq:loss}
\end{align}
where the delta-penalty expectation is computed over a fixed input
grid covering $[-2,2]$ in standardised space and ``od'' denotes
off-diagonal contributions. The $\lambda_\tau$ prior breaks a
scale ridge between $\tau^2$ and delta magnitude (doubling all
deltas while quadrupling $\tau^2$ leaves the penalty unchanged);
$\sigma = 2$ in log-space leaves any plausible $\tau^2$
essentially unpenalised.

\paragraph{Optimisation.} All parameters, including $\log\tau^2$,
are optimised jointly with Adam~\cite{kingma2014}; $\log\tau^2$
uses a $10\times$ higher learning rate. A warmup phase disables
the hierarchical penalty so the pool establishes shared structure
before the deltas compete. Sequential training (pool first, then
deltas with the pool frozen) fails: the pool absorbs
unit-specific signal in stage one, the deltas converge near zero
in stage two, and with near-zero deltas the penalty contributes
near-zero gradient to $\log\tau^2$, which stays at
initialisation. Empirically, sequential training yields
$\tau^2 \in [1.0001, 1.0023]$ (uninformative) versus
$[0.84, 1.51]$ under joint training.

\begin{table}[t]
\caption{Training hyperparameters (all studies unless noted).}
\label{tab:hyper}
\begin{tabular}{lll}
\toprule
Parameter & Value & Note \\
\midrule
Hidden width $H$ & 32 & per source--target pair \\
Hidden layers & 1 & softplus activation \\
Pool LR & $3\times10^{-4}$ & Adam \\
$\log\tau^2$ LR & $3\times10^{-3}$ & $10\times$ pool LR \\
Warmup epochs & 50 & penalty disabled \\
Total epochs & 600 & 500 in the mixed-panel study \\
$\lambda_\pool$ & 0.10 & $\ell_1$, off-diagonal pool \\
$\lambda_\delta$ & 0.02 & $\ell_1$, off-diagonal delta \\
$\lambda_\tau$ & 0.01 & Gaussian, $\sigma=2$ in log \\
$m_\tau$ & $\log 0.5$ & matches initialisation \\
Weight decay & $10^{-3}$ & pool and delta parameters \\
Validation fraction & 10\% & per-unit, last-window holdout \\
\bottomrule
\end{tabular}
\end{table}

\paragraph{Mixed-panel study configuration.} Paired design, eight
replications. Per replication, one shared graph and thirty
stabilised unit matrices are drawn at the high heterogeneity
level; arms: mixed (ten units each at $\Tc = 80, 40, 25$) and
three homogeneous controls (all thirty units at each length),
each a single joint fit with one shared $\tau^2$. Evaluation uses
the per-unit external holdout convention above
(Table~\ref{tab:hyper}).

\paragraph{Second-panel estimator protocol.} The frozen
implementation is used unmodified with the hyperparameters of
Table~\ref{tab:hyper} ($K = 1$; Pool~A, cold-start, and the
common-mean forecaster at 400 epochs). Normalisation uses the
mean and standard deviation of the stacked training rows, applied
to all rows. The random state is reset before each estimator
family with a fixed offset, identically on the raw and demeaned
panels, so the two arms start from the same initial parameters;
seeds 42, 123, and 7. With one variable per unit, the
implementation's $\ell_1$ terms on off-diagonal contributions
average over an empty set and are vacuous (their value is
undefined and their gradient zero); checkpoint selection uses
held-out MSE from the forward pass and is unaffected, and every
fitted model is checked for finite parameters. Per-date squared
errors for every unit, seed, arm, and input scale are released, so
the block bootstrap of Section~\ref{sec:rv} can be rerun or
replaced without refitting.

\section{Benchmark Card}
\label{app:card}

\emph{Tasks.} Task 1 (regime recovery): four-class classification
of a panel's generating regime (heterogeneity on/off $\times$
common factor on/off). Task 2 (outcome prediction): binary
prediction, from pre-fit statistics alone, of whether the
hierarchical estimator beats its own pool component on held-out
MSE.

\emph{Labels.} Task 1: generator parameters (known by
construction). Task 2: realized held-out outcomes of the frozen
length--hetero\-geneity sweep (H-NAVAR vs.\ Pool~B per
replication).

\emph{Metrics.} Task 1: per-condition and overall accuracy with
condition-stratified bootstrap intervals. Task 2: AUC and best
single-threshold balanced
accuracy.

\emph{Splits and seed policy.} Calibration: 50 replications per
cell at base geometry, seed stream A. Held-out: 50 replications
per cell per condition, disjoint seed stream B, spanning fresh
seeds, $\Tc \in \{15,25,80\}$, $C \in \{25,100\}$, $N{=}8$,
strong nonlinearity, and intermediate regimes. Sweep: fully
deterministic condition-seed formula; regeneration verified
against archived values before use.

\emph{Supported inputs.} Any diagnostic that maps a stacked panel
plus unit lengths to per-panel statistics, with a declared
calibration rule; NumPy reference implementations provided.

\emph{Current entries.} Task 1: raw index, weighted
DerSimonian--Laird, REML, unweighted moment correction
(reference), and Pesaran--Yamagata under its native rule and
under the pooled-median calibration rule (current leader).
Task 2: cross-validation linear selector, pre-fit $\SNR$
(reference), $\Tc \cdot \SNR$, and $\BVnc$, each scored against
the neural and the linear target.

\emph{Selection policy.} Entries that select among candidate
statistics or calibration rules must report a nested or
split-half audit; the reference entry's audit re-selects $\SNR$
in both halves (evaluation AUC 0.933/0.882).

\emph{Known failure modes and scope.} Detection limit at
$\Tc{=}15$ (one-sided false positives from truncation bias);
weak common factors below the $\CRCnc$ detection floor;
pooled-median calibration is a variable estimator of a
gap point (bootstrap threshold interval $[0.047, 0.129]$ for
$\BVnc$); absolute Task-2 thresholds are geometry-bound;
front-aligned residual pairs hide a common factor on unbalanced
panels with a shared calendar end (use calendar alignment); the
suite covers unbalanced lengths on the diagnostic side only and
does not yet include missingness, breaks, heavy tails, or
heteroskedasticity (Section~\ref{sec:benchmark}). The practitioner
rules of Section~\ref{sec:guidance} apply to each case.

\section{Panel Documentation}
\label{app:panel}

\sloppy
The real-data component is a V-Dem-derived panel (1900--2007). The
ten indicators, selected following \citet{coppedge2017} as
proximate, similar-intensity, and outcome variables for democratic
development, are, by V-Dem/source variable identifier:
\texttt{v2x\_polyarchy}, \texttt{v2csprtcpt},
\texttt{v2clrspct}, \texttt{v2xps\_party},
\texttt{v2csantimv}, \texttt{v2csanmvch\_6},
\texttt{v2csanmvch\_7}, \texttt{ecgrowth},
\texttt{navco\_viol}, and \texttt{hardpres}; definitions are in
the V-Dem codebook~\cite{coppedge2020vdem} and source
documentation. Preprocessing, applied in this order: restrict to
the ten indicators plus country and year identifiers; drop
country-years with any missing indicator; retain countries with at
least 15 remaining consecutive-coverage years (134 countries);
hold out the chronologically last five years of each country with
at least 20 years for estimator evaluation; global
$z$-normalisation on the stacked training rows. The bundled panel
file, its row count (18{,}604), and the per-country coverage are
in the released artifacts.

\section{Sweep Design and Additional Tables}
\label{app:sweep}
\label{app:tables}

\paragraph{Length--heterogeneity sweep.} Homogeneous-length
panels with $N = 5$ variables, $C = 20$ units, over $\Tc \in
\{15, 25, 40, 80, 150\}$ and perturbation scale $\hetscale \in
\{0.0125, 0.0625, 0.25\}$ applied to the nonzero entries of a
shared stable graph (unit matrices exceeding spectral radius
$0.95$ are shrunk toward the pool), eight replications per cell.
Estimator families fit per panel with the external-holdout
convention; hierarchy benefit is the H-NAVAR versus Pool~B
held-out MSE gap.

\balance
\paragraph{Five-estimator comparison on the democracy panel.}
The second panel's four-family comparison is Table~\ref{tab:rv}.
Per-cell held-out accuracies, the mixed-panel per-arm table and
contrast figure, and the sweep plotted in the $(\Tc, \BVnc)$
plane are in the supplement.

\begin{table}[t]
\caption{Held-out predictive MSE on V-Dem, pooled across three
seeds ($n = 336$ country-seed observations). $\Delta$ is
H-NAVAR's MSE minus the method's (negative: H-NAVAR better);
wins is the share of country-seed pairs H-NAVAR wins. Cross-seed
standard deviations of headline percentages are below $0.015$.
}
\label{tab:fiveest}
\setlength{\tabcolsep}{4.5pt}
\begin{tabular}{lccc}
\toprule
Method & MSE & $\Delta$ & Wins \\
\midrule
Pool A (standalone)   & 0.159 & $+0.020$ & 26\% \\
Pool B (H-NAVAR pool) & 0.216 & $-0.037$ & 75\% \\
H-NAVAR (full)        & 0.179 & ---      & ---  \\
Cold-start            & 0.249 & $-0.070$ & 75\% \\
mlVAR                 & 1.244 & $-1.065$ & 89\% \\
\bottomrule
\end{tabular}
\end{table}

H-NAVAR loses on absolute MSE to Pool~A while beating Pool~B in
75\% of country-seed pairs. The Pool~A advantage reflects
training regime, not capacity: Pool~A is optimised purely for
predictive accuracy on the pooled panel, while Pool~B's
parameters are shaped by the simultaneous fitting of
unit-specific deltas. The recommendation is therefore
objective-conditioned: when the goal is pure prediction, a
standalone pooled model is the appropriate reference and the
hierarchical machinery is not indicated; when the goal is
unit-specific structure with shrinkage, H-NAVAR versus Pool~B is
the relevant comparison. mlVAR's higher absolute MSE is
consistent with linear models underperforming on nonstationary,
regime-shifting indicators; we do not claim this holds
universally.

\end{document}